\documentclass[aps,prx,reprint,superscriptaddress]{revtex4-2}

\usepackage{amsmath}
\usepackage{amssymb}
\usepackage{wasysym}
\usepackage{graphicx}
\usepackage{hyperref}
\usepackage{xcolor}
\usepackage{bm}  
\usepackage{orcidlink}
\usepackage{physics2}
\usephysicsmodule{ab, ab.braket}  
\usepackage{siunitx}  
\DeclareSIUnit\gauss{G}
\DeclareSIUnit\bohr{\ensuremath{a_0}}
\usepackage{csquotes}
\usepackage{CJKutf8}

\begin{document}

\title{High-fidelity coherent control of \texorpdfstring{$^{87}$Sr}{87Sr} nuclear-spin qubits in a cryogenic environment}

\author{Xintong~Su (\begin{CJK*}{UTF8}{gbsn}苏欣桐\end{CJK*})${}^{\orcidlink{0009-0002-5645-5795}}$}
\thanks{These authors contributed equally.}
\author{Roberto~Franco${}^{\orcidlink{0000-0002-4582-1326}}$}
\thanks{These authors contributed equally.}
\author{Valerio~Amico${}^{\orcidlink{0009-0009-5174-9736}}$}
\author{Jonas~Drotleff${}^{\orcidlink{0000-0003-2093-5017}}$}
\author{Justin~M\"uller${}^{\orcidlink{0009-0006-1093-1599}}$}
\author{Dalila~Rivero${}^{\orcidlink{0000-0001-9078-8441}}$}
\author{Junhyeok~Hur${}^{\orcidlink{0000-0002-2656-7019}}$}
\affiliation{Physikalisches Institut, Eberhard Karls Universit\"at T\"ubingen, 72076 T\"ubingen, Germany}
\author{Christian~Gro\ss${}^{\orcidlink{0000-0003-2292-5234}}$}
\email{christian.gross@uni-tuebingen.de}
\affiliation{Physikalisches Institut and Center for Integrated Quantum Science and Technology, Eberhard Karls Universit\"at T\"ubingen, 72076 T\"ubingen, Germany}

\date{\today}

\begin{abstract}
	Nuclear spins of alkaline-earth atoms offer a promising qubit encoding for neutral-atom quantum processors.
	The isotope $^{87}$Sr features ten nuclear-spin states in its electronic ground state, but the equal energy spacing complicates the isolation of a qubit subspace.
	Furthermore, entangling gates in neutral-atom processors typically rely on coupling to Rydberg states, which are susceptible to the electromagnetic environment, in particular, to thermal radiation.
	Here, we demonstrate high-fidelity control of $^{87}$Sr nuclear-spin qubits in an optical tweezer array inside a cryogenic environment.
	We show that strong magnetic fields allow us to solve the control challenge of isolating a qubit subspace out of the ten-state nuclear-spin manifold and demonstrate qubit control characterized by randomized benchmarking at the permille infidelity level.
	Superconducting coils of large inductance generate the magnetic field, and we demonstrate a coherence time of several hundred milliseconds and its extension to the multi-second scale by a single spin-echo pulse.
	Our results show that high-fidelity control of a qubit embedded in a large nuclear spin is compatible with a shielded cryogenic environment, and they pave the way toward a full architecture for cryogenic quantum computation with alkaline-earth atoms.
\end{abstract}

\maketitle

\section{Introduction}

Arrays of individually trapped neutral atoms are driving the current progress in quantum computing in several respects~\cite{saffman2026}.
The key strength of the platform is the dynamical connectivity enabled by qubit transport during the computation~\cite{beugnon2007, bluvstein2022}.
All key physical-qubit operations required for quantum error correction have already been demonstrated at fidelities approaching or exceeding fault-tolerant thresholds.
These include high-fidelity local single- and two-qubit gates~\cite{evered2023, finkelstein2024, tsai2025, muniz2025, radnaev2025, bluvstein2026, bojovic2026, kiefer2026, senoo2026, evered2026}, as well as state-resolved mid-circuit readout and qubit re-initialization~\cite{deist2022, singh2023, norcia2023, lis2023, graham2023, huie2023, finkelstein2024, bluvstein2026}, with schemes for detecting leakage and loss during circuit execution~\cite{scholl2023, ma2023, bluvstein2026, zhang2026, senoo2026, atomcomputing2026}.
Experiments have demonstrated programmable quantum-computing architectures directly exploiting various aspects of the dynamical connectivity~\cite{bluvstein2022, bluvstein2024, salesrodriguez2025, reichardt2025, muniz2025a, atomcomputing2026, bluvstein2026, lib2026}.
In parallel, with advances in precision control, new techniques have substantially increased the achievable array sizes and enabled continuous operation of neutral-atom arrays~\cite{manetsch2025, gyger2024, chiu2025, holman2026}.
While flexible optical trapping underlies many of the key strengths of neutral-atom quantum computing, the finite depth of optical traps makes atom loss a significant error channel.
This challenge has been addressed through the development of erasure-detection schemes~\cite{scholl2023, ma2023, bluvstein2026, zhang2026, senoo2026, atomcomputing2026}, as well as iterative and continuous atom-replenishment techniques~\cite{norcia2024, gyger2024, chiu2025, li2026}.
Together, these advances establish neutral-atom platforms as rapidly maturing architectures that combine high-fidelity physical operations with system-level scalability and flexible connectivity, providing the ingredients for scalable quantum error correction and logical quantum computation.

Nuclear spins of alkaline-earth(-like) atoms are particularly attractive qubits.
While their electronic ground-state energies depend only weakly on the magnetic field, narrow optical transitions provide state-selective control and detection~\cite{barnes2022, ma2022, jenkins2022, nakamura2024}.
Most experiments with nuclear-spin qubits in optical tweezers use $^{171}$Yb with a nuclear spin of $1/2$ directly providing a two-level system.
In contrast, $^{87}$Sr has a nuclear spin of $9/2$ and thus ten ground-state sublevels.
This widens the possibilities, offering room for qudit encoding~\cite{omanakuttan2021, omanakuttan2023, omanakuttan2024, ahmed2025} and quantum simulation~\cite{gasferrer2026}.
But the large state space also poses a control challenge: the sublevels are equally spaced, such that electromagnetic driving at their energy difference couples the entire manifold.
The isolation of two levels has already been demonstrated at low magnetic field, using tensor light shifts in an ultracold gas~\cite{ahmed2025} or a light-shifted leakage state in optical tweezers~\cite{barnes2022}.
However, the latter scheme critically relies on the polarization of the isolation light, and no qubit benchmarking has been reported so far.

Implementing a full quantum processor on neutral-atom qubits requires entangling gates, which typically rely on highly excited \emph{Rydberg states}.
Thermal radiation limits the lifetime of these states by driving transitions to nearby Rydberg states~\cite{goldschmidt2016, festa2022}.
The incoherently produced contaminant states interact strongly with the coherently controlled atoms and cause spatially correlated errors~\cite{zeiher2016, boulier2017, jin2026, zhang2026a}, which are particularly challenging for quantum error correction.
Mitigation of this process requires broadband suppression of the thermal radiation, which can be achieved in a cryogenic environment.
In such systems, experiments with alkali atoms have shown extended Rydberg lifetimes~\cite{cantatmoltrecht2020, jin2026a}, reduced correlated loss~\cite{zhang2026a} and a universal gate set~\cite{jin2026}.
However, no fully shielded architecture has been reported for alkaline-earth atoms.

Here, we demonstrate the isolation and high-fidelity control of $^{87}$Sr nuclear-spin qubits in a cryogenically shielded tweezer array.
Superconducting coils of large (several henries) inductance generate a magnetic field of about \qty{400}{\gauss}, at which the Zeeman splitting of the ${}^3\mathrm{P}_1$ state exceeds its linewidth by four orders of magnitude.
This allows us to isolate a qubit subspace purely spectrally.
We characterize the qubit by Clifford randomized benchmarking and find a Clifford gate fidelity of \num{0.9977(4)}, corresponding to a native gate fidelity of \num{0.9994(1)}.
We find a coherence time of about \qty{300}{\milli\second} limited by eddy currents in the cold copper shields and show that it can be extended to multiple seconds by a single echo pulse.
The stable cryogenic environment results in excellent vacuum conditions, reducing background-gas collisions and allowing tweezer-scattering-limited trap lifetimes of about ten minutes~\cite{schymik2021, pichard2024, zhang2025, kumar2026}.
Our architecture isolates the cryogenic processor region spectrally and spatially from the room-temperature qubit preparation zone, which enables asynchronous operation in the two zones, a key requirement for continuous processor operation.
Our results establish cryogenic $^{87}$Sr nuclear-spin qubits as a feature-rich architecture for scalable and continuous neutral-atom quantum processing.

\begin{figure}[t]
	\centering
	\includegraphics{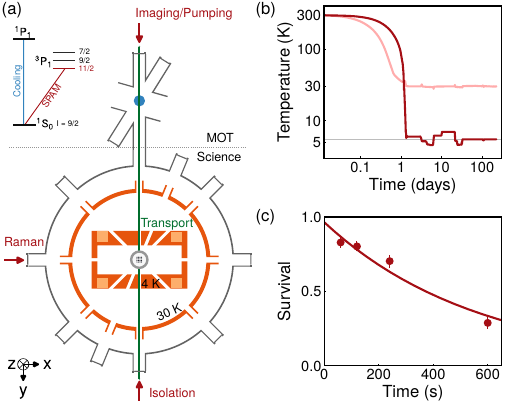}
	\caption{\textbf{Experimental setup.}
		(a) Schematic of the two main experimental chambers and the laser beam configuration.
		The outer vacuum chamber is outlined in gray and the outer \qty{30}{\kelvin} and inner copper shields in orange.
		Gravity is along the +z axis aligned with the cryogenic objective indicated by the gray circle with an illustrated tweezer pattern in its center.
		The superconducting coils (light orange) create a homogeneous magnetic field along the +y axis.
		The transport lattice connecting the MOT to the science chamber is indicated by the green line.
		The Raman beams propagate perpendicular to the field and the isolation beam parallel to it.
		The imaging and optical pumping beam is counter-propagating to the isolation beam.
		The inset in the upper left illustrates the relevant fine-structure states of $^{87}$Sr together with the blue \qty{461}{\nano\meter} transition used for initial laser cooling and the \qty{689}{\nano\meter} transition used for further cooling, state preparation and measurement (SPAM) and for qubit control.
		(b) Science chamber cooldown temperature curve with the outer (inner) shield in light (dark) red.
		The gray line marks the target temperature of the inner shield.
		(c) Tweezer trap lifetime measurement in the cryogenic environment.
		The solid line is an exponential fit, which we use only to extract the $1/e$ lifetime.
		The data visibly deviate from the exponential, with a loss rate that increases with the hold time, as expected for heating by off-resonant light scattering.
		Error bars denote one standard error of the mean when they exceed the marker size.}
	\label{fig:1}
\end{figure}

\section{Experimental platform}

Our experimental platform separates the cryogenic part, the \emph{science chamber}, from the preparation zone of the magneto-optical trap (MOT) held at room temperature.
For the $^{87}$Sr MOT we follow the standard approach of a broad-line capture phase utilizing the \qty{461}{\nano\meter} transition followed by a narrow-line stage at \qty{689}{\nano\meter} to realize samples at a few microkelvin (see Appendix~\ref{app:exp}).
The atoms are then loaded into a one-dimensional optical lattice implemented with two counter-propagating \qty{518}{\nano\meter} laser beams to optically transport the atoms from the MOT chamber to the science chamber over a distance of \qty{34}{\centi\meter} [\autoref{fig:1}(a)].
The cloud temperature after transport is about one microkelvin, bounded above by the finite depth of the transport lattice.
The cryogenic science chamber is cooled by a Gifford--McMahon closed-cycle cryostat equipped with a helium-gas-based vibration isolation stage.
Three layers isolate the atoms from the environment, each maintained at a different temperature.
The outermost is the room-temperature ultrahigh-vacuum housing, followed by a copper shield held at about \qty{30}{\kelvin} to limit the thermal radiation load on the inner shield.
This inner layer can be stabilized down to \qty{4.8}{\kelvin} (Appendix~\ref{app:exp}) while in this work we set it to \qty{5.5}{\kelvin}.
To minimize the thermal radiation arriving at the atoms, the shields have only small openings for optical access, covering a fraction of less than \num{5e-3} of the solid angle.
Two graphite plates inside the inner shield absorb thermal radiation entering through these openings.
For the generation of optical tweezer arrays, high-NA optical access is mandatory, and we integrate an achromatic cryogenic objective with a numerical aperture of \num{0.6} and a field of view of about \qty{70}{\micro\meter} attached to the innermost layer.

In \autoref{fig:1}(b) we show the temperature evolution of the two shields during a typical cooldown.
This process takes about \qty{30}{\hour}, and the cryogenic environment has been maintained stably for over \num{250} days without interruptions.
Two charcoal-filled boxes inside the inner shield provide sustained cryopumping.
The trap-lifetime measurement in \autoref{fig:1}(c) was carried out after more than eight months of continuous operation of the cryogenic system, demonstrating its operational stability.
The $1/e$ lifetime of the single atoms trapped in the tweezers without cooling is \qty{570(70)}{\second}.
This is consistent with recoil heating due to off-resonant scattering of the tweezer light on the $\mathrm{5s}^2\,{}^1\mathrm{S}_0 \leftrightarrow \mathrm{5s5p}\,{}^1\mathrm{P}_1$ transition at a rate of $\Gamma_\mathrm{sc} \approx \qty{0.4}{\second^{-1}}$ (see Appendix~\ref{app:trapdepth}).
Each scattered photon increases the energy of the atom on average by twice the recoil energy $E_\mathrm{rec}$, such that an atom initially at rest reaches the trap depth $U_0$ after $t_\mathrm{heat} \approx U_0 / (2 E_\mathrm{rec} \Gamma_\mathrm{sc}) \approx \qty{800}{\second}$.
The initial thermal energy and the stochastic nature of the heating reduce this time.

The innermost cryogenic shield holds a pair of superconducting coils of about \qty{10}{\centi\meter} diameter in Helmholtz configuration, which low-pass filter current changes with a time constant of about one second.
We drive these coils at \qty{0.72}{\ampere} to generate a field of \qty{405.6}{\gauss}, which we hold constant throughout and between experimental runs.
At this field, our two qubit states $\ket|0> \equiv \ket|9/2, -9/2>$ and $\ket|1> \equiv \ket|9/2, -7/2>$, labeled by $\ket|F, m_F>$, are separated by a Zeeman splitting of \qty{74.8}{\kilo\hertz}, which is the same for all pairs of adjacent Zeeman states in the $F = 9/2$ ground-state manifold.
The Zeeman splitting is much larger in the manifolds of ${}^3\mathrm{P}_1$, on the order of \qty{100}{\mega\hertz}, exceeding the linewidth (about \qty{7}{\kilo\hertz}) of the ${}^1\mathrm{S}_0 \leftrightarrow {}^3\mathrm{P}_1$ transition by more than four orders of magnitude.

\begin{figure}[t]
	\centering
	\includegraphics{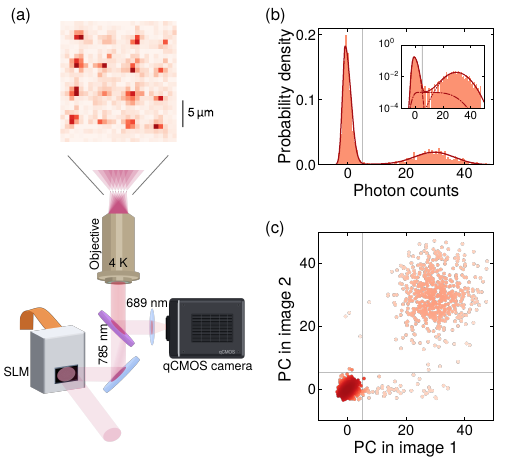}
	\caption{\textbf{Single-qubit imaging in the cryogenic science chamber.}
		(a) Simplified schematic of tweezer array generation and imaging optics with an averaged fluorescence image of a $4 \times 4$ optical tweezer array.
		(b) Single-atom imaging performance.
		The histogram shows the photon-count distribution of one selected site with a semi-logarithmic plot as inset.
		We fit the histogram with an asymmetric Gaussian for the zero-occupation signal (long dashed), a symmetric Gaussian for the single-occupation signal (short dashed) and a loss-induced plateau (dash-dotted).
		The gray line indicates the threshold for determining the presence or absence of an atom.
		(c) Two-image correlation histogram of the photon counts (PC) for the same site as in (b) with the discrimination threshold as gray lines used for the determination of the survival probability.}
	\label{fig:2}
\end{figure}

After transporting the atoms to the science chamber, we load them into a holographically generated tweezer array, building on techniques established for strontium~\cite{norcia2018, cooper2018}.
For the tweezers, we use an external-cavity diode laser amplified by a tapered amplifier at \qty{785}{\nano\meter}, which is available commercially or can be home-built.
This wavelength is sufficiently red-detuned from the narrow ${}^1\mathrm{S}_0 \leftrightarrow {}^3\mathrm{P}_1$ transition and the approximately 1000-times broader ${}^3\mathrm{P}_1 \leftrightarrow \mathrm{5s6s}\,{}^3\mathrm{S}_1$ transition at \qty{688}{\nano\meter}.
This puts our tweezers into the near-infrared spectral window, where attractive Sisyphus cooling can be used for detection~\cite{covey2019, urech2022, gasferrer2026}.
We choose the tweezer polarization linear and parallel to the magnetic field, for which the excited state of the imaging transition is more strongly trapped than the ground state.
We set the depth of the tweezers to \qty{115}{\micro\kelvin}, corresponding to a differential light shift of \qty{-900}{\kilo\hertz} on the closed imaging transition $\ket|0> \leftrightarrow \ket|{}^3\mathrm{P}_1, F = 11/2, m_F = -11/2>$, with a relative variation of about $\pm\num{0.05}$ across the array (see Appendix~\ref{app:trapdepth}).

We prepare the atoms in $\ket|0>$ by optical pumping immediately after they are loaded into the tweezers.
We use an electro-optic modulator to generate frequency sidebands on the \qty{689}{\nano\meter} beam that propagates from the MOT chamber to the science chamber [\autoref{fig:1}(a)], such that the same beam can be used for optical pumping, parity projection and imaging.
This beam is circularly polarized and drives $\sigma^-$ transitions.
Thanks to the large Zeeman splitting of ${}^3\mathrm{P}_1$, the other polarization components are far off resonance, so that the polarization purity is not critical.
For state preparation in $\ket|0>$, we apply nine resonant pumping pulses that consecutively drive the $\ket|{}^1\mathrm{S}_0, F = 9/2, m_F> \leftrightarrow \ket|{}^3\mathrm{P}_1, F = 11/2, m_F - 1>$ transitions, starting from $\ket|m_F = 9/2>$.
Afterwards, we apply a \qty{400}{\milli\second} pulse on the imaging transition, slightly detuned by \qty{+30}{\kilo\hertz} from the average in-trap resonance.
This pulse performs parity projection, leaving at most one atom in each trap.

For detection, we use an empirically optimized imaging sequence that toggles between two frequencies near the resonance at the trap bottom~\cite{urech2022}.
While a single frequency tuned to the resonance at the center of the trap should be optimal for ideal arrays, our dual-frequency scheme helps to mitigate the effects of the inhomogeneous trap depths, which spread the in-tweezer resonances over about \qty{100}{\kilo\hertz}, more than ten times the linewidth.
A typical tweezer image for a $4 \times 4$ tweezer array with a spacing of \qty{5}{\micro\meter} after parity projection and averaged over \num{1733} shots is shown in \autoref{fig:2}(a).
We achieve an average discrimination fidelity of \num{0.980(3)} over the entire array with a survival of \num{0.901(2)} between consecutive images (Appendix~\ref{app:narrowline}).
Histograms for a selected site, with a discrimination fidelity of \num{0.990(1)} and a survival of \num{0.91(1)}, are shown in \autoref{fig:2}(b) and (c).
In Appendix~\ref{app:narrowline}, we provide details on the imaging and the modeling.
Discrimination and survival are both limited by the inhomogeneity, which can be reduced in the future~\cite{chew2024}, but currently forces us to choose imaging parameters suitable for the entire array.
The fundamental limit to discrimination and survival fidelities using this state-resolved single-beam imaging scheme is due to state-changing scattering induced by the tweezer light on the ${}^3\mathrm{P}_1 \leftrightarrow {}^3\mathrm{S}_1$ transition.
At our wavelength, about $10^5$ photons can be scattered before a state-changing event occurs, which would allow us to reach permille-level infidelities using single-photon-sensitive cameras.
The large Zeeman shift in the ${}^3\mathrm{P}_1$ manifold makes our imaging naturally state-selective~\cite{gasferrer2026}, an alternative to optical Stern--Gerlach separation~\cite{plassmann2026}.
After imaging the atoms in $\ket|0>$ in a first image to extract the probability of occupation $P_0$, we pump atoms in $\ket|1>$ to $\ket|0>$ and image again to measure $P_1$.
Before a third image we pump all other states in the ground-state manifold to $\ket|0>$ to extract the leakage probability $P_L$.

\section{Isolation of a nuclear-spin qubit}

\begin{figure}[t]
	\centering
	\includegraphics{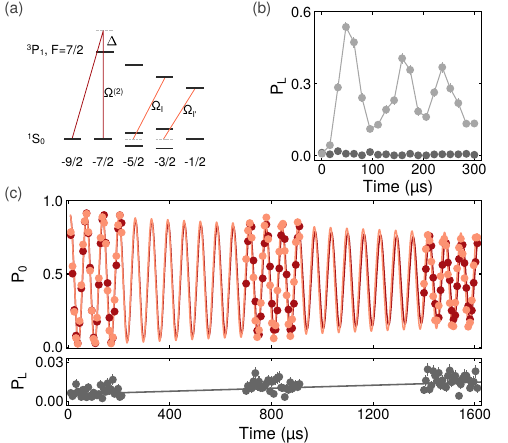}
	\caption{\textbf{Isolation of the nuclear-spin qubits.}
		(a) $^{87}$Sr nuclear-spin qubit encoding and isolation scheme.
		The qubit states (red) are coupled by the Raman beam pair with Rabi frequency $\Omega^{(2)}$.
		Two isolation beams drive $\sigma^+$ transitions of the two neighboring ground-state Zeeman levels $\ket|9/2, -5/2>$ and $\ket|9/2, -3/2>$, splitting the states by the respective Rabi frequencies $\Omega_I$ and $\Omega_{I'}$.
		(b) Leakage suppression.
		The qubit subspace leakage probability $P_L$ during a Raman pulse with a duration $t$ is shown in gray (light gray) with (without) the isolation beams.
		The light gray line is a guide to the eye.
		(c) Rabi oscillations of the nuclear-spin qubits.
		The probability of detecting atoms in $\ket|0>$ ($P_0$) is shown for the \qty{461}{\nano\meter} MOT beams off (dark red) and on (light red).
		The solid lines show the fits $P_0(t) = A \cos(\Omega^{(2)} t)\, e^{-t/\tau} + B$ to extract the Raman Rabi frequency and the $1/e$ decay time.
		The leakage ($P_L$) scatters more than expected from statistics due to fast unresolved oscillations in and out of the subspace with a slow linear trend that we extract by the gray fit.
		Error bars denote one standard error of the mean when they exceed the marker size.}
	\label{fig:3}
\end{figure}

We control the nuclear-spin qubit states $\ket|0>$ and $\ket|1>$ by coherently coupling them via a two-photon Raman transition.
However, the Zeeman splitting in the ground-state manifold is linear in the magnetic field, such that adjacent transitions have the same frequency~\cite{thekkeppatt2025}.
Thus, a Raman laser pair resonant with the $\ket|0> \leftrightarrow \ket|1>$ transition can also couple $\ket|1>$ to the neighboring states, leading to leakage out of the qubit subspace.
We prevent this leakage by laser-controlled spectral isolation of the qubit subspace~\cite{barnes2022, ahmed2025} and demonstrate a new high-field-enabled scheme that is robust against polarization impurities of the isolation beams [see \autoref{fig:3}(a) and Appendix~\ref{app:isolation}].

Our Raman beams are detuned by $\Delta/(2\pi) = \qty{+413}{\mega\hertz}$ relative to the highest-energy Zeeman sublevel of the ${}^3\mathrm{P}_1$ manifold, $\ket|{}^3\mathrm{P}_1, F = 7/2, m_F = -7/2>$, which dominates the Raman coupling.
The beams are derived from the same laser, frequency-shifted before the optical fiber delivering them to the atoms and coupled into the fiber with mutually perpendicular linear polarizations.
This scheme ensures mode matching and suppresses fiber-induced phase noise up to slow polarization drifts.
The overlapped beams are aligned orthogonal to the magnetic field, such that they drive $\sigma^+$ and $\pi$ transitions.
Further details on the Raman scheme are discussed in Appendix~\ref{app:speed}.

To isolate the qubit subspace, we couple the states $\ket|9/2, -5/2>$ and $\ket|9/2, -3/2>$ of the ground state to $\ket|7/2, -3/2>$ and $\ket|7/2, -1/2>$ of the ${}^3\mathrm{P}_1$ manifold, inducing Autler--Townes splittings $\Omega_I = 2\pi \times \qty{2.2}{\mega\hertz}$ and $\Omega_{I'} = 2\pi \times \qty{2.9}{\mega\hertz}$.
We found the addressing of the second transition to be necessary to suppress leakage via four-photon Raman coupling.
Importantly, neither of the two excited states can be coupled directly to the qubit states for any polarization, as such transitions would require $|\Delta m_F| \geq 2$.
In \autoref{fig:3}(b) we show the leakage suppression due to the isolation beams.
Without the isolation beams, the population periodically leaks out of and revives into the qubit subspace, with a frequency of about \qty{10}{\kilo\hertz}.
In contrast, when the isolation beams are present, the atoms remain inside the qubit subspace.

In this configuration we drive Rabi oscillations between $\ket|0>$ and $\ket|1>$ at a frequency of $\Omega^{(2)} = 2\pi \times \qty{15.562(5)}{\kilo\hertz}$ with a $1/e$ decay time of $\tau = \qty{3.5(4)}{\milli\second}$, corresponding to approximately 54 oscillation periods, see \autoref{fig:3}(c).
This is more than ten times faster than the $2\pi \times \qty{1.16}{\kilo\hertz}$ reported for the low-field scheme, where the achievable isolation limits the Rabi frequency~\cite{barnes2022}.
The relative variation of the Rabi frequency across the array is less than \num{0.01}.
From the slow linear increase of $P_L$ with the pulse duration, we extract a leakage rate out of the qubit subspace of \num{5.8(6)e-3} per \unit{\milli\second}, see \autoref{fig:3}(c).
To demonstrate the isolation of the qubits in the science chamber from the MOT, we repeated the measurement with the blue-MOT beams on.
The fitted $1/e$ decay time is $\tau = \qty{4.8(8)}{\milli\second}$, unaffected by the presence of the strong blue light in the MOT chamber.
This shows that our architecture can readily be upgraded for asynchronous operation, a critical requirement for continuous operation in the science chamber.

\section{Coherence time and randomized benchmarking}

\begin{figure}[t]
	\centering
	\includegraphics{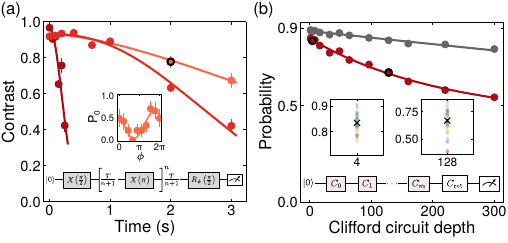}
	\caption{\textbf{Coherence characterization and benchmarking.}
		(a) Ramsey measurements.
		The inset shows the Ramsey sequence with $n$ spin-echo pulses.
		For fixed $T$, we extract the contrast from a sinusoidal fit to the signal obtained by scanning the phase $\phi$ of the last pulse; the inset shows an example for the data point marked by the black circle.
		The data for zero, one and three echo pulses are shown in increasingly light shades of red and the solid lines show the fits to extract the coherence times.
		(b) Clifford randomized benchmarking.
		The raw return probability $P_0$ is shown in dark red.
		The offset from unity at the smallest circuit depth is due to state preparation and measurement errors.
		Each data point is the average over 61 random Clifford sequences, each repeated about 20 times.
		The insets show the return probabilities for the individual random sequences (the color represents one Clifford sequence) and their ensemble average (black cross) for the two marked data points.
		The probability to remain in the qubit subspace (gray) decays more slowly than the return probability, signaling that leakage is not the dominant error.
		Both solid lines are exponential fits to extract the gate error and leakage as detailed in the main text.
		The lower inset depicts the randomized benchmarking sequence of $m+1$ randomly chosen Clifford gates $C_{0\ldots m}$ and the return gate $C_\mathrm{ret}$.
		Error bars denote the uncertainty of the fitted contrast in (a) and one standard error of the mean in the inset of (a) and in (b), when they exceed the marker size.}
	\label{fig:4}
\end{figure}

To characterize the qubit coherence during idling, we perform Ramsey measurements as shown in \autoref{fig:4}(a).
We implement the standard Ramsey sequence using an $X(\pi/2)$ gate, followed by a wait time $T$ and a final $R_\phi(\pi/2)$ gate, where $R_\phi(\theta)$ denotes a rotation by $\theta$ about the equatorial axis of the Bloch sphere at azimuthal angle $\phi$.
The isolation beams are on during the Raman pulses and switched off during the wait time.
Optionally, one or three spin-echo pulses $X(\pi)$ are inserted symmetrically during $T$.
The contrast $C(T)$ is extracted by scanning the phase $\phi$ over one period and then fitted as a function of $T$ with a stretched exponential $C(T) = C_0 \exp[-(T/T_2)^\alpha]$.
We find $\alpha = \num{2.0(2)}$, \num{2.3(2)} and \num{1.6(3)} for zero, one and three echo pulses, compatible with two in all cases.
This is the expected exponent for slow noise~\cite{kuhr2005, cywinski2008} that can efficiently be eliminated by the echo pulses.
The fitted $1/e$ decay times $T_2$ for the three cases are \qty{288(16)}{\milli\second}, \qty{3.18(14)}{\second} and \qty{6.0(13)}{\second}.
Slow drifts of the magnetic field limit the coherence time.
They are primarily due to eddy currents in the cryogenic copper shields induced by the changing magnetic field in the MOT chamber.
We measure peak changes of about \qty{0.3}{\gauss} at the atomic position, which take \qty{30}{\second} to settle.
While this effect is mostly repeatable from shot to shot and can be taken into account in the control sequence, we expect a small part of it to induce temporal fluctuations of the magnetic field.
In the future, we expect to further reduce the effect of externally changing fields on the qubit by using the superconducting coils in persistent-current (closed-loop) mode, in which flux conservation suppresses changes of the field.

Finally, we use Clifford randomized benchmarking to characterize our single-qubit gates, implemented globally on the array.
The Clifford gates are compiled based on two native gates, chosen to be the $X(\pi/2)$ and $Y(\pi/2)$ gates, where the latter is realized by shifting the phase of the Raman drive.
The compilation results in an average of 4.0 native gates per Clifford gate.
In the implementation of each native gate, we shape the pulse amplitudes with a $\sin^2$ envelope, which makes the pulses more robust against the counter-rotating term (see Appendix~\ref{app:speed}).
Randomized benchmarking~\cite{knill2008, magesan2011} uses a randomly generated sequence~\cite{nielsen2020} of $m+1$ Clifford gates where the first randomizes the initial state, and a final return gate is chosen to bring the qubit back to $\ket|0>$ in the absence of errors [see \autoref{fig:4}(b)].
By fitting the decay in the return probability with $P_0 = A (1 - 2 \varepsilon)^m + B$, where $A$ and $B$ account for constant state preparation and measurement errors, we extract a raw single-qubit Clifford gate fidelity of $1 - \varepsilon = \num{0.9977(4)}$.
An exponential fit to the probability to remain in the qubit subspace $P_0 + P_1$~\cite{wood2018} reveals a leakage rate of \num{4.0(2)e-4} per Clifford gate.
With four native gates per Clifford, the raw Clifford gate fidelity corresponds to an average native-gate fidelity of \num{0.9994(1)}.
Our choice of native gates has not been optimized for the best Clifford fidelity.
Utilizing virtual $Z$ rotations~\cite{mckay2017}, the average number of pulses per Clifford gate can be reduced from four to one such that we can expect the leakage rate to be reduced by a factor of four and a Clifford fidelity on par with the native gate fidelity.

To identify the limitations, we compare the measured error of $\varepsilon = 2.3 \times 10^{-3}$ per Clifford gate to estimates of the individual contributions, which we summarize in Appendix~\ref{app:budget}.
First, the isolation beams admix ${}^3\mathrm{P}_1$ character predominantly into the $\ket|1>$ state, which induces scattering.
For the chosen parameters, this contributes an error of about $5 \times 10^{-4}$ per Clifford gate, comparable to the measured leakage.
Resolving the benchmarking by array column reveals a gradient of the Clifford gate error, which we attribute to a variation of the isolation-induced light shift by a few $10^{-2}$ (about \qty{200}{\hertz}) across the array (see Appendix~\ref{app:leakage}).
This contributes about half of the observed error and the best column reaches a raw Clifford gate fidelity of \num{0.9988(6)}.
Additionally, fiber-induced drifts of the Raman beam polarization and power result in a slowly changing light shift and two-photon Rabi frequency.
Relative changes at the $10^{-2}$ level result in infidelities at the $10^{-3}$ level.
The drifts and the light-shift inhomogeneity are of technical nature and can be reduced by a better alignment of the Raman beam polarizations to the fiber axis and by a more homogeneous isolation beam.

\section{Conclusion and outlook}

We have demonstrated coherent control of nuclear-spin qubits encoded in two of the ten $^{87}$Sr ground-state Zeeman sublevels in a blackbody-radiation-shielded cryogenic environment.
Utilizing a high-magnetic-field-enabled isolation scheme with Raman coupling, we demonstrate a competitive single-qubit Clifford fidelity~\cite{saffman2026}.
Our native gates realize any rotation on the Bloch sphere with a duration of about \qty{30}{\micro\second}, compared to a coherence time of seconds.
This shows the feasibility of using isotopes with a large nuclear spin for quantum computation with single-qubit gate errors below the threshold of quantum error correction~\cite{fowler2012}.
Coherent control may be extended to more states of the ten-dimensional Hilbert space, allowing for efficient qudit encoding~\cite{omanakuttan2021, omanakuttan2023, omanakuttan2024, ahmed2025} and quantum simulation~\cite{gasferrer2026}.
The demonstrated architecture is compatible with asynchronous operation for qubit replenishment and two-photon Rydberg excitation through the ${}^3\mathrm{P}_1$ state, providing a route to two- and multi-qubit entangling gates.
We estimate that the cryogenic shielding leads to an approximately 50-fold reduction of blackbody-radiation-driven Rydberg decay, enhancing the Rydberg-state lifetime and mitigating correlated errors when operations are repeated at a high rate.
Together, these capabilities provide a path toward a scalable processor size and deep-circuit operation for repeated quantum error-correction cycles~\cite{chiu2025, bluvstein2026}.

\bigskip
\begin{acknowledgments}
	This work received funding from the German Federal Ministry of Research, Technology and Space (BMFTR) via the project 13N16086.
	We also acknowledge funding from the Horizon Europe program HORIZON-CL4-2022-QUANTUM-02-SGA via the project 101113690 (PASQuanS2.1), from the Deutsche Forschungsgemeinschaft via the JST-DFG 2024 Japanese-German Joint Call for Proposals on \enquote{Quantum Technologies} (Japan-JST-DFG-ASPIRE 2024) under DFG Grant No.~554561799, and from the Alfried Krupp von Bohlen und Halbach Foundation.
	J.H. acknowledges support from the education and training program of the Quantum Information Research Support Center, funded through the National Research Foundation of Korea (NRF) by the Ministry of Science and ICT (MSIT) of the Korean government (Grant No.~RS-2023-NR057243).
	D.R. acknowledges funding from the S\~ao Paulo Research Foundation (FAPESP) under Grant No.~2025/26240-5.
\end{acknowledgments}

\bigskip
\textbf{Author Contributions:} All authors contributed extensively to the
planning, data acquisition, or analysis of the results presented here.

\bigskip
\textbf{Data availability:}
The experimental and theoretical data and evaluation scripts that support the findings of this study will be available on Zenodo.

\bigskip
\textbf{Conflicts of Interest:}
The authors declare no conflict of interest.

\appendix

\section{Experiment details}
\label{app:exp}

\textbf{Preparation of the cold-atom source.} We use an effusion cell operating at \qty{550}{\degreeCelsius} as our atom source.
The hot atomic beam is first slowed by a Zeeman slower and then captured in magneto-optical traps (MOTs) operating on the $\mathrm{5s}^2\,{}^1\mathrm{S}_0 \leftrightarrow \mathrm{5s5p}\,{}^1\mathrm{P}_1$ (blue) and $\mathrm{5s}^2\,{}^1\mathrm{S}_0 \leftrightarrow \mathrm{5s5p}\,{}^3\mathrm{P}_1$ (red) transitions.
We load the atoms into a 3D blue MOT for \qty{0.8}{\second} at a gradient of \qty{63}{\gauss\per\centi\meter}.
The blue transition has a natural linewidth of $2\pi \times \qty{30}{\mega\hertz}$.
The red MOT operates on the ${}^1\mathrm{S}_0$ ($F = 9/2$) $\leftrightarrow$ ${}^3\mathrm{P}_1$ ($F = 11/2$) transition, which has a natural linewidth of $\Gamma = 2\pi \times \qty{7.48}{\kilo\hertz}$~\cite{nicholson2015}.
It consists of two stages: a sawtooth-wave adiabatic passage (SWAP) MOT and a single-frequency MOT. During the \qty{100}{\milli\second} SWAP MOT, the frequency of the MOT beams is modulated with a sawtooth waveform from $-780\,\Gamma$ to $+17\,\Gamma$ with a period of \qty{27}{\micro\second}, while the intensity is ramped down from $4000\,I_\mathrm{sat}$ to $1600\,I_\mathrm{sat}$, where $I_\mathrm{sat}$ denotes the saturation intensity, and the magnetic-field gradient is ramped from \qty{4.6}{\gauss\per\centi\meter} to \qty{3.4}{\gauss\per\centi\meter}.
In the single-frequency stage, the frequency modulation is switched off and the detuning is ramped from $-45\,\Gamma$ to $-2\,\Gamma$ over \qty{100}{\milli\second}.
Meanwhile, the intensity is switched to $500\,I_\mathrm{sat}$ and ramped down to $10\,I_\mathrm{sat}$ while the field gradient is kept at \qty{3.4}{\gauss\per\centi\meter}.
We then hold the cloud at the final settings for \qty{80}{\milli\second} to let it thermalize.
Throughout the red MOT, an electro-optic modulator additionally modulates the MOT beams at \qty{1463.228}{\mega\hertz}, so that a sideband drives the ${}^1\mathrm{S}_0$, $F = 9/2$ $\leftrightarrow$ ${}^3\mathrm{P}_1$, $F = 9/2$ transition and mixes the nuclear-spin states.
At the end of the red MOT stage, the temperature of the cloud is \qty{2.65(5)}{\micro\kelvin}.

\textbf{Optical transport.} After the atoms are cooled in the red MOT, they are loaded into a 1D optical lattice formed by a Gaussian beam and a quasi-Bessel beam with a wavelength of \qty{518}{\nano\meter}.
The quasi-Bessel beam is generated by an axicon with a cone angle of \qty{0.5}{\degree}.
The quasi-Bessel beam holds the atoms against gravity, while the much larger Gaussian beam relaxes the alignment requirements.
The lattice is accelerated to \qty{3.11}{\meter\per\second} within \qty{90.8}{\milli\second} by ramping the frequency of the quasi-Bessel beam with an acousto-optic modulator (AOM).
The lattice then moves at constant speed for \qty{20.25}{\milli\second} and is decelerated to rest within \qty{90.8}{\milli\second}.
Overall, we achieve a transport efficiency of about \num{0.35} from the MOT chamber to the science chamber in about \qty{200}{\milli\second} at \qty{405.6}{\gauss}.

\textbf{Cryostat.} The closed-cycle cryocooler is equipped with a vibration isolation stage (VIS). The VIS is composed of two parts with concentric copper rings that are connected only by a soft rubber bellows. Helium gas fills the space between the concentric copper rings and provides a thermal link between the parts while isolating vibrations. The helium in the VIS has to stay gaseous, which sets a lower limit on the temperature of the inner copper shield: its temperature can be stabilized down to \qty{4.8}{\kelvin}, but for easier operation and lower helium loss, we operate at \qty{5.5}{\kelvin}. The inner cryogenic shield is designed with minimal openings toward the room-temperature environment. These openings cover a fraction of less than \num{5e-3} of the solid angle seen by the atoms. Assuming thermal radiation at \qty{300}{\kelvin} from the openings and at \qty{5.5}{\kelvin} from all other directions, we estimate that the blackbody-radiation-driven decay of $\mathrm{5s}n\mathrm{s}\,{}^3\mathrm{S}_1$ Rydberg states with effective principal quantum numbers between 40 and 70 is reduced by a factor of about 50 compared with a room-temperature environment.

\textbf{Magnetic fields.} The superconducting coils, with an inductance of \qty{2.8}{\henry}, are connected to a persistent-current switch, which enables operation in persistent-current mode. To charge the coils, the switch is heated above its critical temperature, which introduces a finite resistance into the circuit. Once charging is complete, the switch is cooled below the critical temperature to close the superconducting loop. The current then circulates in the loop even when the external power supply is disconnected. However, the persistent-current switch was open when the data for this work were taken. Therefore, the magnetic-field changes in the MOT chamber when switching from the blue to the red MOT induce eddy currents in the copper shields, which then change the field at the position of the atoms in the science chamber. We measured a shift of the closed imaging transition of up to \qty{700}{\kilo\hertz} with a settling time of \qty{30}{\second}.
To mitigate this effect, we use a fixed experimental cycle time of at least \qty{4.5}{\second}. This limitation of the cycle rate is, however, not fundamental, even with an open switch. The field changes are largely deterministic and can be compensated by feed-forward control.

\section{Tweezers}
\label{app:trapdepth}

The phase pattern of the tweezer array is imposed on the tweezer beam by a liquid-crystal spatial light modulator (SLM, Hamamatsu LCOS-SLM X15213-02).
For the data presented in this work, the average trap depth of the tweezers is \qty{115}{\micro\kelvin} (with a relative variation of about $\pm\num{0.05}$), with average trap frequencies of \qty{45.3(22)}{\kilo\hertz} [\qty{7.2(10)}{\kilo\hertz}] radially (axially).
With this configuration, the atoms in the ground state scatter photons from the tweezer light at a rate of about \qty{0.4}{\second^{-1}}, dominated by the $\mathrm{5s}^2\,{}^1\mathrm{S}_0 \leftrightarrow \mathrm{5s5p}\,{}^1\mathrm{P}_1$ transition, which heats the atoms and limits their lifetime in the tweezers, as shown in \autoref{fig:1}(c).

The trap depth is determined from a spectroscopic measurement on the imaging transition $\ket|0> \leftrightarrow \ket|\mathrm{5s5p}\,{}^3\mathrm{P}_1, F = 11/2, m_F = -11/2>$.
For each tweezer, we record the fluorescence as a function of the imaging frequency and fit a Gaussian with a constant offset to obtain the resonance frequency.
We repeat this measurement at two settings of the tweezer power that differ by a factor of $a = 1.4$.
The differential light shift $h\,\delta\nu$ of the imaging transition in the tweezer can be expressed as
\begin{equation}
	h\,\delta\nu = -(\alpha_e - \alpha_g) \frac{I_0}{2 \varepsilon_0 c},
	\label{eq:light-shift}
\end{equation}
where $I_0$ is the peak intensity of the tweezer and $\alpha_g$ ($\alpha_e$) is the polarizability of the ground (excited) state.

Assuming that the power of each tweezer is proportional to the power setting, the change $\delta_\mathrm{LS}$ of the resonance frequency between the two settings yields the peak intensity of the tweezers.

The ground-state trap depth at the higher power setting therefore follows directly from the measured shift
\begin{equation}
	U_0 = \frac{\alpha_g I_0}{2 \varepsilon_0 c} = \frac{\alpha_g}{\alpha_e - \alpha_g} \frac{a h |\delta_\mathrm{LS}|}{a - 1}.
	\label{eq:trap-depth}
\end{equation}
We use the calculated polarizabilities at \qty{785}{\nano\meter}, $\alpha_g = 296.3$~a.u. and $\alpha_e = 408.7$~a.u.~\cite{kiruga2026}.

\section{Imaging with the narrow line}
\label{app:narrowline}

Our imaging scheme relies on the narrow transition $\ket|0> \leftrightarrow \ket*|\mathrm{5s5p}\,{}^3\mathrm{P}_1, F = 11/2, m_F = -11/2>$.
The excited state is more strongly trapped than the ground state, allowing for attractive Sisyphus cooling by exciting the atoms near the bottom of the trap.
To compensate for heating during parity projection, we apply a \qty{200}{\milli\second} cooling pulse red-detuned by \qty{75}{\kilo\hertz} from the resonance at the trap bottom.
During imaging, we interleave imaging pulses of \qty{0.3}{\milli\second} with pulses of \qty{0.1}{\milli\second}, red-detuned by \qty{105}{\kilo\hertz} from the imaging frequency to mitigate the inhomogeneity of the trap depths across the array, following the protocol of Ref.~\cite{urech2022}.
For a total exposure time of \qty{266.7}{\milli\second}, we infer from the detected fluorescence a scattering rate of approximately \qty{2e3}{\second^{-1}} during the imaging pulses, corresponding to about 400 scattered photons per atom and image.
We optimize the imaging parameters for the best average imaging fidelity over the array.

A fundamental limitation of narrow-line imaging arises from tweezer-induced off-resonant scattering on the $\mathrm{5s5p}\,{}^3\mathrm{P}_1 \leftrightarrow \mathrm{5s6s}\,{}^3\mathrm{S}_1$ transition, which has a natural linewidth of $2\pi \times \qty{11.3}{\mega\hertz}$~\cite{porsev2008}. Under our imaging conditions, the atoms spend a fraction of approximately \num{0.04} of the imaging-pulse time in the $\mathrm{5s5p}\,{}^3\mathrm{P}_1$ state, during which they can be excited by the tweezer light to the $\mathrm{5s6s}\,{}^3\mathrm{S}_1$ state.
Subsequent decay can populate either the long-lived metastable $\mathrm{5s5p}\,{}^3\mathrm{P}_0$ and $\mathrm{5s5p}\,{}^3\mathrm{P}_2$ states or, via the $\mathrm{5s5p}\,{}^3\mathrm{P}_1$ state, other nuclear-spin states in the ground-state manifold. Both processes can remove the atom from the imaging cycle and, even with repumping, lead to a loss of spin-state information.

Irrespective of the imaging intensity and detuning, each scattered photon corresponds to an average dwell time of $1/\Gamma \approx \qty{21}{\micro\second}$ in the ${}^3\mathrm{P}_1$ state.
For a given tweezer depth and wavelength, the processes described above therefore introduce a fixed loss probability $p_\mathrm{loss}$ per scattered photon.
For typical optical tweezers with depths of around \qty{100}{\micro\kelvin} and wavelengths near \qty{800}{\nano\meter}, we estimate $p_\mathrm{loss}$ to be of the order of $10^{-5}$. The imaging survival probability after scattering $N$ photons is thus bounded by $e^{-p_\mathrm{loss} N}$.

An additional limitation in our experiment arises from the variation in tweezer depths across the array, resulting in a spread of approximately \qty{100}{\kilo\hertz} in the differential light shift of the imaging transition.
Since the two imaging frequencies are set globally, the conditions for efficient photon scattering and cooling cannot be simultaneously optimized for all tweezers.
We attribute the observed imaging loss primarily to this inhomogeneity, which prevents us from reaching the limit set by the tweezer-induced scattering discussed above.

Taking the imaging loss into account, we characterize the discrimination fidelity by fitting the photon-count distributions of individual tweezers with a model that includes the loss fraction as a parameter.
The histograms exhibit two distinct peaks corresponding to empty tweezers and tweezers occupied with single atoms, respectively.
The lost atoms result in reduced fluorescence counts and an additional contribution between the two peaks.
We fit each histogram by the probability density
\begin{equation}
	\begin{split}
		P(x) = {} & (1 - q) f_\mathrm{e}(x)                            \\
		          & + q [(1 - \ell) f_\mathrm{a}(x) + \ell f_\ell(x)],
	\end{split}
	\label{eq:histogram}
\end{equation}
where $x$ is the number of detected photons.
$f_\mathrm{e}$ is the distribution for empty traps, an asymmetric Gaussian that accounts for the tail of the camera background, and $f_\mathrm{a}$ is a Gaussian distribution for atoms that remain trapped throughout the exposure.
$f_\ell$ describes atoms lost at a random time during the exposure: for a given loss time, the counts follow a Gaussian whose mean increases with the loss time, and averaging over the loss time gives a plateau between the two peaks.
$f_\mathrm{e}$, $f_\mathrm{a}$ and $f_\ell$ are normalized, and the filling fraction $q$ and lost fraction $\ell$ are free fit parameters.
$P(\mathrm{a}|\mathrm{e})$ denotes the probability that the counts of an empty trap lie above the threshold $x_\mathrm{th}$, and $P(\mathrm{e}|\mathrm{a})$ the probability that the counts of an atom, including one lost during the exposure, lie below it.
The threshold is chosen to minimize the fraction of misassigned shots, $(1 - q) P(\mathrm{a}|\mathrm{e}) + q P(\mathrm{e}|\mathrm{a})$.
The discrimination fidelity is then defined as
\begin{equation}
	\mathcal{F} = 1 - \frac{1}{2} \left[P(\mathrm{a}|\mathrm{e}) + P(\mathrm{e}|\mathrm{a})\right].
	\label{eq:imaging-fidelity}
\end{equation}
Averaged over the array, $\mathcal{F} = \num{0.980(3)}$.
The fitted loss agrees with the loss measured between consecutive images.

\section{Qubit isolation at high magnetic field}
\label{app:isolation}

The qubit can be isolated from the remaining nuclear-spin states by applying light near-resonant with a ${}^1\mathrm{S}_0 \leftrightarrow {}^3\mathrm{P}_1$ transition from the leakage state $\ket|m_F = -5/2>$.
At low magnetic fields, where adjacent excited-state Zeeman sublevels are separated by only a few megahertz, the selectivity of the isolation light relies primarily on polarization selection rules.
In the scheme demonstrated in Ref.~\cite{barnes2022}, $\sigma^-$ light addresses the transition $\ket|m_F = -5/2> \leftrightarrow \ket|F = 7/2, m_F = -7/2>$, while transitions from the qubit states to the $F = 7/2$ manifold are forbidden for this polarization.
However, the same excited state can be accessed from the qubit states via $\pi$ and $\sigma^+$ transitions with larger line strengths.
Even small polarization impurities can therefore induce near-resonant scattering from the qubit states.
Because the isolation transition is weak, sufficient isolation also requires high intensities.

At our magnetic field of \qty{405.6}{\gauss}, adjacent Zeeman sublevels within the ${}^3\mathrm{P}_1$, $F = 7/2$ manifold are separated by more than \qty{100}{\mega\hertz}, enabling us to isolate the qubit through spectral selectivity.
We employ $\sigma^+$ light to address the transitions $\ket|m_F = -5/2> \leftrightarrow \ket|F = 7/2, m_F = -3/2>$ and $\ket|m_F = -3/2> \leftrightarrow \ket|F = 7/2, m_F = -1/2>$.
Neither of the addressed excited states in this isolation scheme is accessible from the qubit states via electric-dipole transitions of any polarization.
Polarization impurities can only couple the qubit states to far-detuned transitions, as does the $\sigma^+$ component, which makes the isolation scheme robust against polarization imperfections.
Another advantage of this scheme is that the addressed isolation transitions are more than 30 times stronger than the isolation transition used at low magnetic field.
Therefore, lower intensities are required to achieve the same isolation strength.

From the isolation-induced shift of the qubit transition frequency of \qty{7.0}{\kilo\hertz} and the power ratio of 1:2 between the two isolation beams, we infer optical Rabi frequencies of $\Omega_I \approx 2\pi \times \qty{2.2}{\mega\hertz}$ and $\Omega_{I'} \approx 2\pi \times \qty{2.9}{\mega\hertz}$ for the transitions from $\ket|m_F = -5/2>$ and $\ket|m_F = -3/2>$, respectively.
Residual Raman coupling to the dressed states of $\ket|m_F = -5/2>$ gives rise to spontaneous scattering out of the subspace at a rate of approximately $(\Omega^{(2)})^2 \Gamma / \Omega_I^2 \approx \qty{2.4}{\second^{-1}}$, which amounts to about $5 \times 10^{-4}$ per Clifford gate. This is comparable to the observed leakage rate out of the qubit subspace.
Increasing the isolation intensity suppresses this contribution but increases direct off-resonant scattering from the qubit states.
The optimal isolation strength is therefore determined by the balance between these two mechanisms.
The largest contribution to the direct scattering arises from the off-resonant coupling of $\ket|1> = \ket|m_F = -7/2>$ to $\ket|F = 7/2, m_F = -5/2>$ by the isolation beam addressing $\ket|m_F = -5/2>$.
This transition is detuned by the splitting $\delta \approx 2\pi \times \qty{123}{\mega\hertz}$ between the excited states $\ket|F = 7/2, m_F = -5/2>$ and $\ket|F = 7/2, m_F = -3/2>$, which results in a scattering rate of approximately $\Gamma \Omega_I^2 / (2\delta)^2 \approx \qty{3.8}{\second^{-1}}$, corresponding to about $5 \times 10^{-4}$ per Clifford gate; some of these scattering events return the atom to $\ket|1>$ and cause errors within the qubit subspace rather than leakage.

\begin{figure}[t]
	\centering
	\includegraphics{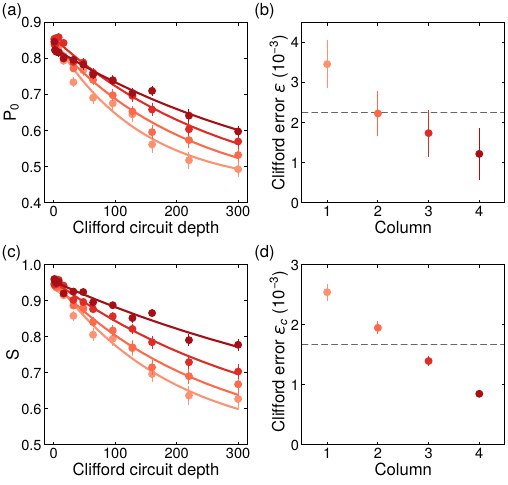}
	\caption{\textbf{Randomized benchmarking per array column.}
		(a) Raw return probability $P_0$ and (c) conditioned return probability $S$ versus Clifford circuit depth for columns 1 to 4, shown in increasingly dark shades of red, for the same data set as in \autoref{fig:4}(b).
		Each column comprises four tweezers.
		The solid lines are exponential fits (see text).
		(b) Raw and (d) conditioned Clifford gate error per column, extracted from the fits in (a) and (c).
		The dashed gray lines show the corresponding values for the full array.
		Error bars denote one standard error of the mean in (a) and (c) and the fit uncertainty in (b) and (d), when they exceed the marker size.}
	\label{fig:5}
\end{figure}

\begin{table*}[t]
	\caption{Estimated contributions to the raw error per Clifford gate of the full array.
		Here, $t_C \approx \qty{177}{\micro\second}$ is the duration of a Clifford gate, $n_g = 4.0$ the average number of native gates per Clifford gate and $r = 10^{-2}$ the assumed relative change of the Raman beam parameters.}
	\label{tab:budget}
	\begin{ruledtabular}
		\begin{tabular}{lcc}
			Contribution                                       & Estimate                                   & Error ($10^{-4}$) \\
			\hline
			Inhomogeneity of the isolation light shift         & Appendix~\ref{app:leakage}                 & 11                \\
			Scattering of the isolation light                  & $\Gamma \Omega_I^2 t_C / (2\delta)^2$      & 7                 \\
			Raman coupling to the dressed leakage state        & $\Gamma (\Omega^{(2)})^2 t_C / \Omega_I^2$ & 4                 \\
			Drifts of the Raman Rabi frequency and light shift & $n_g (\pi r)^2 / 12$                       & 3                 \\
			\hline
			Sum                                                &                                            & 25                \\
			Measured                                           &                                            & 23(4)             \\
		\end{tabular}
	\end{ruledtabular}
\end{table*}

\section{Counter-rotating effects in the Raman scheme}
\label{app:speed}

For nuclear-spin qubits, one limit on the gate speed is set by the counter-rotating term: once the Rabi frequency approaches the qubit splitting, the rotating-wave approximation (RWA) breaks down.
In a typical Raman two-photon scheme, the Hamiltonian can be written as
\begin{equation}
	\begin{split}
		H/\hbar = {} & \frac{\omega_q}{2} \sigma_z + \frac{\Omega^{(2)}}{2} \left[\cos(\omega t + \varphi) \sigma_x + \sin(\omega t + \varphi) \sigma_y\right] \\
		             & + \frac{\eta \Omega^{(2)}}{2} \left[\cos(\omega t + \varphi) \sigma_x - \sin(\omega t + \varphi) \sigma_y\right],
	\end{split}
	\label{eq:counter-H}
\end{equation}
where $\omega_q$ is the qubit frequency, $\omega$ and $\varphi$ are the difference frequency and the relative phase of the Raman beams, and $\sigma_{x,y,z}$ are the Pauli operators of the qubit.
The co-rotating term describes the absorption of a photon from one beam and the emission of a photon into the other beam, and the counter-rotating term describes the reverse process.
The parameter $\eta$ is the strength of the counter-rotating term relative to the co-rotating term.
For a linearly polarized drive, e.g., a radio-frequency field~\cite{ma2022}, $\eta$ is 1.
The same holds for the Raman schemes developed for $^{171}$Yb~\cite{jenkins2022, muniz2025}.
In this case, the counter-rotating term is not negligible when $\Omega^{(2)} \sim \omega_q$. Therefore, experiments usually operate in the regime where the RWA is valid~\cite{ma2022, muniz2025}, which limits the Rabi frequency or the gate speed of these single-qubit operations.
For our scheme with a detuning of $\Delta/(2\pi) = \qty{+413}{\mega\hertz}$ from $\ket|{}^3\mathrm{P}_1, F = 7/2, m_F = -7/2>$, the co-rotating term corresponds to the absorption of a photon from the $\sigma^+$ beam and the emission of a photon into the $\pi$ beam, while the counter-rotating term requires the absorption of a $\pi$ photon and the emission of a $\sigma^-$ photon into the other beam, via excited states with $m_F = -9/2$. These have no $F = 7/2$ component, so only the levels of the ${}^3\mathrm{P}_1$ $F = 9/2$ and $F = 11/2$ manifolds, which are detuned by a few gigahertz from the Raman beams, contribute to this process.
Including the couplings to all sublevels, we obtain $\eta \approx 0.1$ for our Raman scheme.

Since the Bloch--Siegert shift~\cite{bloch1940} scales with $\eta^2$, it can be neglected for our qubits: at our peak Rabi frequency, it amounts to about \qty{10}{\hertz}, compared with about \qty{900}{\hertz} for $\eta = 1$.
This relaxes the limitation and allows high-fidelity single-qubit operations at Rabi frequencies that are a sizable fraction of the qubit splitting.
Below $\Omega^{(2)} = 2 \omega_q$, where the counter-rotating term becomes resonant, it only shifts the qubit frequency by the Bloch--Siegert shift, reduced by $\eta^2$, and adds a fast motion of the Bloch vector with an amplitude of $\eta \Omega^{(2)} / (2 \omega_q)$, about 0.01~rad at our drive ($\Omega^{(2)} / \omega_q \approx 0.23$, $\eta \approx 0.1$).
The Bloch--Siegert shift is the same for every pulse. The fast motion, however, leaves each pulse with a residual rotation that depends on the phase of the drive at the start of the pulse, so that with pulses starting at arbitrary times it would vary from gate to gate.
We shape the Raman pulses with a $\sin^2$ amplitude envelope, which makes them more robust against the counter-rotating term.
Moreover, consecutive pulses start at intervals of \qty{44.2}{\micro\second}, three periods of the Raman difference frequency of \qty{67.81}{\kilo\hertz} (the qubit frequency of \qty{74.8}{\kilo\hertz} lowered by the isolation-induced shift of \qty{7.0}{\kilo\hertz}, see Appendix~\ref{app:isolation}), so that every pulse starts at the same phase of the drive.
The residual rotation is therefore the same for every gate of a given type and can be calibrated, so that the counter-rotating term does not limit the gate speed at our parameters.
There are also other ways to overcome the limit of the qubit splitting for spin qubits~\cite{jenkins2022, london2014}, but they are beyond the scope of this work.

\section{Leakage-aware and column-resolved benchmarking}
\label{app:leakage}

To separate leakage out of the qubit subspace from errors within it, we analyze the probability to remain in the qubit subspace and the conditioned return probability separately~\cite{chen2025}.
We define $R = P_0 + P_1$ as the probability of remaining in the qubit subspace, where $P_0$ ($P_1$) is the probability of ending up in $\ket|0>$ ($\ket|1>$) after the circuit.
To extract the leakage error, we fit $R = A_R (1 - \varepsilon_L)^m$, shown in \autoref{fig:4}(b) in gray, where $\varepsilon_L$ is the probability per Clifford gate of leaving the qubit subspace, including atom loss, and $A_R$ accounts for SPAM errors.
This form assumes the same leakage probability for every Clifford gate.
To extract the computational error, we determine the conditioned return probability $S = P_0 / (P_0 + P_1)$.
We fit $S = 1/2 + A_S (1 - 2 \varepsilon_c)^m$ for $m = 1$ to $300$, where $\varepsilon_c$ quantifies the computational error per Clifford gate and $A_S$ is a fitted amplitude that accounts for SPAM errors.
We apply both analyses to each column of the array, using the data set of \autoref{fig:4}(b).
The results for the raw return probability $P_0$ and the conditioned return probability $S$ are shown in \autoref{fig:5}.
We find a clear gradient of the computational error across the array, while the leakage error is the same for all columns within the uncertainties.
The best column (column 4) reaches a raw Clifford gate fidelity of \num{0.9988(6)}, corresponding to a native gate fidelity of \num{0.9997(2)}, and a conditioned Clifford gate fidelity of \num{0.99915(6)}.
We attribute this gradient to the inhomogeneity of the isolation-beam intensity across the array.
This inhomogeneity causes a variation of the isolation-induced light shift of the qubit frequency and therefore of the two-photon detuning.
Attributing the gradient of the raw Clifford gate error entirely to this detuning, we infer that the isolation-beam intensity varies by about \num{0.03} across the array.
In the future, we expect to improve the homogeneity of the isolation beam by optimizing the beam shaping and alignment, which should make the gate fidelity higher and more uniform across the array.

\section{Error budget}
\label{app:budget}

In \autoref{tab:budget}, we summarize simple estimates of the individual contributions to the error per Clifford gate.
A Clifford gate is based on an average of $n_g = 4.0$ native gates, which start at intervals of $t_g = \qty{44.2}{\micro\second}$ (Appendix~\ref{app:speed}), and hence takes $t_C = n_g t_g \approx \qty{177}{\micro\second}$.

For the two scattering processes, we multiply the rates given in Appendix~\ref{app:isolation} by the Clifford gate duration $t_C$.
The off-resonant scattering of the isolation light at a rate of $\Gamma \Omega_I^2 / (2\delta)^2 \approx \qty{3.8}{\second^{-1}}$ results in an error of about \num{7e-4}, and the Raman coupling to the dressed states of $\ket|m_F = -5/2>$ with the scattering rate $\Gamma (\Omega^{(2)})^2 / \Omega_I^2 \approx \qty{2.4}{\second^{-1}}$ in about \num{4e-4}.
The latter transfers the atom out of the qubit subspace and is comparable to the measured leakage error of $\varepsilon_L = \num{4.0(2)e-4}$.
Both rates hold for an atom in $\ket|1>$, and we count every scattering event as an error, such that these estimates tend to slightly overestimate the contributions.

The remaining contributions are unwanted rotations of the qubit, which we convert into gate errors.
A small rotation by an angle $\varphi$ results in an infidelity of $\sin^2(\varphi/2)\,\sin^2\theta$ for a state at a polar angle $\theta$ relative to the rotation axis on the Bloch sphere.
Averaging $\sin^2\theta$ over the Bloch sphere gives $2/3$, such that the average gate infidelity is $(2/3) \sin^2(\varphi/2) \approx \varphi^2/6$.
This average infidelity is exactly the error $\varepsilon$ extracted from the decay of the return probability in the randomized benchmarking.
To obtain the error per Clifford gate, we add the errors of the $n_g$ native gates, assuming incoherent addition.

A detuning $\delta_q$ of the Raman difference frequency from the qubit transition causes a phase error of $\delta_q t_g$ per native gate, if we treat the entire interval $t_g$ as free evolution, and therefore an error of about $n_g (\delta_q t_g)^2 / 6$ per Clifford gate.
The raw errors of the two outermost columns in \autoref{fig:5} differ by about \num{2e-3}, which corresponds to $\delta_q \approx 2\pi \times \qty{200}{\hertz}$ or about \num{0.03} of the isolation-induced light shift, assuming that the best column is on resonance.
To estimate the contribution of this inhomogeneity to the error of the full array, we use the difference between the raw errors of the full array and of the best column (Appendix~\ref{app:leakage}).

A relative change $r$ of the two-photon Rabi frequency changes the rotation angle of each native gate by $\pi r / 2$, which results in an error of $n_g (\pi r)^2 / 24$ per Clifford gate.
The light shift induced by the Raman beams is of the order of $\Omega^{(2)}$, such that a relative change of this light shift by $r$ leads to a phase error and thus to an error of similar size.
The two contributions add up to $n_g (\pi r)^2 / 12$, which is about \num{3e-4} for $r = 10^{-2}$.

\bibliography{bibliography}

\end{document}